\documentclass[12pt]{iopart}

\usepackage{graphicx}
\usepackage{cite}
\usepackage{color}
\usepackage{url}
\usepackage{comment}

\expandafter\let\csname equation*\endcsname\relax
\expandafter\let\csname endequation*\endcsname\relax
\usepackage{amsmath}
\usepackage{amssymb}
\usepackage{bm}

\newcommand{\id}[0]{\mathbb{I}}

\begin{document}

%\title{Digital quantum simulation of thermal relaxation asymmetries and a quantum Otto engine on IBM quantum processors}

\title[Digital quantum simulation of thermal relaxation asymmetries]{Digital quantum simulation of thermal relaxation asymmetries and a quantum Otto engine on IBM quantum processors}

\author{Victoria Dordyay$^{1}$, Enrique Arroyo$^{1}$, and Daniel Manzano$^{1,2,*}$}

\address{$^1$ Quantum Thermodynamics and Computation Group. Departamento de Electromagnetismo y F\'isica de la Materia, Universidad de Granada, E-18071 Granada, Spain}
\address{$^2$ Instituto Carlos I de F\'isica Te\'orica y Computacional, Universidad de Granada, E-18071 Granada, Spain}

\ead{$^*$manzano@onsager.ugr.es}

\begin{abstract}
Thermal relaxation is a central topic in non-equilibrium quantum thermodynamics. Anomalous relaxation phenomena, such as the Mpemba effect, have opened a new line of research. In parallel, quantum computers are a promising platform for simulating open quantum systems. However, digital quantum computers natively implement unitary gates, so simulating dissipative dynamics requires embedding non-unitary maps in a larger Hilbert space. Here we combine a Choi–Kraus decomposition of the thermal relaxation map, a unitary dilation of each Kraus operator, state purification and single-qubit tomography into a circuit pipeline, and run it on IBM Quantum superconducting processors. We compare the heating and cooling of a qubit in two- and three-temperature quench protocols, in which the initial states are equidistant from the final one, and we implement a single-qubit quantum Otto cycle. On \texttt{ibm\_aachen}, heating is faster than cooling in all three heating-cooling comparisons, as in the exact solution: the exact ratio of thermalisation times is 3.5 towards the common bath (hardware: at least 4.0) and 7.7 in the two-temperature protocol (hardware: 10.4), with the hardware cooling curves about 1.5 times slower than the exact ones. The Otto cycle delivers a net work of 0.399 per cycle (in units of $\hbar \omega$), about $90\%$ of the theoretical value, with efficiency 0.30. These results allow us to benchmark the pipeline and the effect of hardware noise on thermodynamic observables.
\end{abstract}

\section{Introduction}
\label{sec:intro}

The study of open quantum systems is essential for a realistic understanding of physical phenomena, as no quantum system is ever truly isolated from its surrounding environment~\cite{Breuer2002,Gardiner2004,Rivas2012}. The inevitable exchange of energy and information between a principal system and a thermal bath induces dissipation and decoherence, driving the system's density matrix toward a steady state~\cite{Albert2016,Manzano2020,Thingna2021}. Accurately simulating these non-unitary dynamical evolutions is critical for the development of quantum thermodynamics \cite{Alicki1979,Kosloff2013,Binder2018}, energy transport modeling in biological complexes \cite{Huelga2013,Manzano2013,Cao2020}, and the design of autonomous quantum thermal machines~\cite{Linden2010,Zheng2016,Tejero2024}. However, the exact classical simulation of generic open-system dynamics becomes exponentially costly as the system size increases, severely bottlenecking the analysis of complex many-body networks.

Quantum simulation provides a natural platform to circumvent these classical computational limits~\cite{Feynman1982}. Yet, executing open-system dynamics on digital, gate-based quantum computers presents a formidable theoretical and operational challenge: current noisy intermediate-scale quantum (NISQ) devices natively implement unitary gate sequences acting on an initially pure register~\cite{Preskill2018}. To simulate the dissipative processes governed by the Gorini--Kossakowski--Sudarshan--Lindblad (GKSL) master equation, the non-unitary evolution must be embedded into a larger Hilbert space. This is achieved by mapping the continuous-time dynamics to finite-time completely positive trace-preserving (CPTP) maps via the Choi--Kraus representation, and subsequently constructing enlarged unitary operations by dilating each Kraus operator with the Sz.-Nagy construction~\cite{Hu2020, Wang2023}.

A primary motivation for developing this advanced simulation framework is the investigation of far-from-equilibrium thermalization kinetics. In quantum systems, thermal relaxation can present interesting features such as the quantum Mpemba \cite{Carollo2021,AharonyShapira2024} effect; see Ref. \cite{Teza2026} for a review. Recent theoretical work shows that thermal relaxation can be asymmetric: for initial states that are equidistant from the final equilibrium state, heating tends to be faster than cooling~\cite{Lapolla2020,Ibanez2024,Tejero2025}. The effect has been verified experimentally in classical systems~\cite{Ibanez2024}, but it can also be reversed~\cite{Manikandan2021}. This behaviour challenges the quasi-static intuition of classical thermodynamics. 

In this work, we present an end-to-end digital quantum simulation pipeline to explicitly model and observe thermal relaxation asymmetries and cyclic thermodynamic protocols on gate-based quantum processors. By combining branch-resolved unitary dilations of the Kraus operators with an auxiliary state-purification scheme to handle arbitrary mixed thermal states, we map the non-equilibrium kinetics into executable quantum circuits. We systematically investigate thermalization asymmetry through two- and three-temperature quench protocols, tracking state trajectories via quantum fidelity metrics. Furthermore, we test the cyclic composability of our framework by implementing a single-qubit quantum Otto heat engine. Through numerical simulation and hardware execution on IBM Quantum superconducting processors, we benchmark the practical viability of this approach. We stress that the single-qubit problems studied here are trivial for classical computers: the purpose of this work is to benchmark the pipeline and to examine how hardware errors affect asymmetry measurements. 

\section{Theoretical framework}

\subsection{Simulation of Open Quantum Systems on Digital Quantum Computers}
\label{sec:simulation_methodology}

Gate-based quantum processors natively realize unitary transformations on pure state vectors. Consequently, simulating open quantum systems---whose reduced dynamics are non-unitary, trace-preserving, and completely positive  \cite{Choi1975}---requires an algorithmic framework to map dissipative semigroups into circuit-executable operations. In this section, we present an end-to-end computational pipeline that bridges continuous-time Lindblad master equations, finite-time Choi--Kraus operator representations, Sz.-Nagy block-unitary dilations, Schmidt state purification, and quantum state tomography.

The Markovian dynamics of an open quantum system interacting with a thermal reservoir is described by the Gorini--Kossakowski--Sudarshan--Lindblad (GKSL) master equation \cite{Lindblad1976,Gorini1976,Manzano2020}.
\begin{equation}
\frac{d\rho(t)}{dt} = \mathcal{L}[\rho(t)] = -i[H, \rho(t)] + \sum_{k} \left( A_k \rho(t) A_k^\dagger - \frac{1}{2} \{A_k^\dagger A_k, \rho(t)\} \right),
\label{eq:lindblad_map}
\end{equation}
where $H$ is the system Hamiltonian and $\{A_k\}$ are the jump operators associated with dissipative channels (e.g., emission, absorption, or dephasing). The symbol $\mathcal{L}$ represents the Liouvillian superoperator, which acts on density matrices. The state of the system at time $t$ is

\begin{equation}
\rho(t) = \mathcal{E}_t \left[ \rho(0) \right].
\end{equation}
where $\mathcal{E}_t \equiv e^{t \mathcal{L}}$ is the so-called {\it quantum map}. To preserve the properties of density matrices, quantum maps must be trace preserving and completely positive (CPTP). Any map that is CPTP admits an operator-sum (Kraus) decomposition \cite{Kraus1971} in the form

\begin{equation}
\mathcal{E}_t(\rho) = \sum_{\alpha=1}^{n_K} K_\alpha(t) \rho K_\alpha^\dagger(t), \quad \text{with} \quad \sum_{\alpha=1}^{n_K} K_\alpha^\dagger(t) K_\alpha(t) = \id,
\label{eq:kraus_decomp}
\end{equation}
where $\{K_\alpha(t)\}$ are the so-called Kraus operators, whose number is bounded by $n_K \le d^2$, with $d$ the dimension of the system Hilbert space. 

The Kraus operators can be obtained via the Choi--Jamio{\l}kowski isomorphism \cite{Choi1975,Watrous2018}. To do so we start by constructing the unnormalized maximally entangled state $|\Omega\rangle = \sum_{m=0}^{d-1} |m\rangle \otimes |m\rangle$ that belongs to the doubled space $\mathcal{H} \otimes \mathcal{H}$. We define the Choi matrix as 
\begin{equation}
J_t = (\mathcal{E}_t \otimes \mathbb{I}_d)(|\Omega\rangle\langle\Omega|)
\label{eq:choi_matrix}
\end{equation}
complete positivity of $\mathcal{E}_t$, ensures that $J_t \ge 0$. Performing the spectral decomposition we can write it as  $J_t = \sum_{\alpha=1}^{n_K} \lambda_\alpha |\psi_\alpha\rangle\langle\psi_\alpha|$ with $\lambda_\alpha > 0$ (the sum runs over the nonzero eigenvalues). The Kraus operators are calculated as 
\begin{equation}
K_\alpha(t) = \mathrm{unvec}\left( \sqrt{\lambda_\alpha} |\psi_\alpha\rangle \right),
\label{eq:kraus_extraction}
\end{equation}
where $\mathrm{unvec}$ reshapes a vector of length $d^2$ into a $d\times d$ matrix row by row, $|i\rangle\otimes|j\rangle\mapsto|i\rangle\langle j|$, consistent with the ordering in Eq.~\eqref{eq:choi_matrix}. Trace preservation of $\mathcal{E}_t$, i.e.\ $\mathrm{Tr}_1 J_t=\id$ (the trace is over the first, output, factor), is equivalent to the normalisation $\sum_\alpha K_\alpha^\dagger(t) K_\alpha(t) = \id$ in Eq.~\eqref{eq:kraus_decomp}. In practice the Kraus operators can be obtained directly from the Liouvillian with the equivalent construction of Andersson \textit{et al.}~\cite{Andersson2007}, which diagonalises a $d^2\times d^2$ matrix built from $e^{t\mathcal{L}}$. 

An individual Kraus operator $K_\alpha(t)$ is in general not unitary (and by itself it is not a channel: only the full set $\{K_\alpha\}$ defines one), so it cannot be executed directly on a closed quantum register. This complicates the direct simulation of open quantum systems on digital quantum computers. To avoid this restriction we can extend the Hilbert space by the use of dilations \cite{Hu2020}. Since $\|K_\alpha^\dagger K_\alpha\| \le \|\sum_\beta K_\beta^\dagger K_\beta\|=1$, every Kraus operator is a contraction, meaning that its norm fulfills 
\begin{equation}
\|K_\alpha(t)\| \equiv \sup_{|\psi\rangle \neq 0} \frac{\|K_\alpha(t)|\psi\rangle\|}{\||\psi\rangle\|} \le 1.
\label{eq:contraction}
\end{equation}
By the Sz.-Nagy dilation theorem, any contraction on a Hilbert space $\mathcal{H}$ can be embedded into a unitary operator acting on an enlarged space. For a $d \times d$ Kraus operator we construct the $2d \times 2d$ block-unitary matrix as ~\cite{Hu2020,Levy2014}
\begin{equation}
U_\alpha(t) = \begin{pmatrix} K_\alpha(t) & D_{K_\alpha^\dagger(t)} \\ D_{K_\alpha(t)} & -K_\alpha^\dagger(t) \end{pmatrix},
\label{eq:sz_nagy_block}
\end{equation}
where the defect operators are defined by
\begin{equation}
D_{K_\alpha(t)} \equiv \sqrt{\id - K_\alpha^\dagger(t) K_\alpha(t)}, \quad D_{K_\alpha^\dagger(t)} \equiv \sqrt{\id - K_\alpha(t) K_\alpha^\dagger(t)}.
\label{eq:defect_operators}
\end{equation}
Initializing the dilation auxiliary qubit in the ground state $|0\rangle_a$, the action of $U_\alpha(t)$ on the product state $|0\rangle_a \otimes |\psi\rangle$ yields
\begin{equation}
U_\alpha(t) \left( |0\rangle_a \otimes |\psi\rangle \right) = |0\rangle_a \otimes \left( K_\alpha(t) |\psi\rangle \right) + |1\rangle_a \otimes \left( D_{K_\alpha(t)} |\psi\rangle \right).
\label{eq:joint_dilation_action}
\end{equation}
Projecting the auxiliary qubit onto the subspace $|0\rangle_a$ isolates the exact action of the Kraus operator
\begin{equation}
(\langle 0|_a \otimes I_S) \, U_\alpha(t) \, (|0\rangle_a \otimes |\psi\rangle) = K_\alpha(t) |\psi\rangle.
\label{eq:ancilla_projection}
\end{equation}
In a quantum computer this projection is implemented by measuring the auxiliary qubit and discarding the runs in which it is found in $|1\rangle_a$. Each branch $\alpha$ is executed as a separate circuit, which yields the unnormalised state $K_\alpha\rho K_\alpha^\dagger$; the post-selected results of all branches are then summed to reconstruct $\mathcal{E}_t(\rho)$.

\subsection{Thermal Relaxation Asymmetries in Open Quantum Systems}
\label{sec:thermal_asymmetries}

When an open quantum system is brought into contact with a thermal bath, its state undergoes an irreversible relaxation toward the unique Gibbs equilibrium state.
\begin{equation}
\rho_{\text{th}} = \frac{e^{-\beta H}}{\Tr(e^{-\beta H})},
\label{eq:thermal_gibbs}
\end{equation}
where $H$ is the system Hamiltonian and $\beta = (k_B T)^{-1}$ represents the inverse temperature of the reservoir \cite{Breuer2002,Manzano2012}.

In the standard linear response regime, where the initial state is infinitesimally close to the equilibrium state, the dynamics can be described by a linear approximation. Consequently, heating and cooling trajectories exhibit symmetric relaxation rates. However, when the system is driven far from equilibrium, this symmetry is broken.  Under equivalent initial thermodynamic distances from a target equilibrium state, the operational timescale and the dynamical route required to absorb energy from a warmer bath (heating) differ fundamentally from those required to release energy to a colder bath (cooling). This phenomenon is known as the \emph{asymmetry of thermal relaxation processes} \cite{Lapolla2020,Ibanez2024,Tejero2025}.

Relaxation towards equilibrium is controlled by the spectral properties of the Liouvillian superoperator $\mathcal{L}$ that generates the open dynamics given by Eq.~\eqref{eq:lindblad_map}. As this superoperator is non-Hermitian, its eigenvalues $\{\lambda_k\}$ are generally complex numbers with non-positive real parts, $\mathrm{Re}(\lambda_k) \le 0$. The zero eigenvalue $\lambda_0 = 0$ corresponds to the stationary Gibbs state $\rho_{\text{th}}$, while the remaining eigenvalues $\lambda_k$ ($k \ge 1$) govern the decay rates of the transient dynamical modes\footnote{Throughout this paper, we assume the existence of a unique steady state, which is generic in thermal relaxation processes. In contrast, open-system symmetries can lead to degenerate Liouvillians supporting multiple stationary states~\cite{Manzano2018,Thingna2021}, as well as purely oscillating coherences associated with complex-conjugate pairs of Liouvillian eigenvalues with zero real parts~\cite{Albert2016}.}.

The specific system we study in this work is a two-level system (qubit) coupled to a thermal bosonic reservoir, whose dynamics is described by the master equation 

\begin{align}
    \frac{d\rho(t)}{dt} = -i[H(\omega), \rho(t)] &+
\gamma_\uparrow \left( \sigma^+ \rho(t) \sigma^- - \frac{1}{2} \{\sigma^- \sigma^+, \rho(t)\} \right)\nonumber\\
&+
\gamma_\downarrow \left( \sigma^- \rho(t) \sigma^+ - \frac{1}{2} \{\sigma^+ \sigma^-, \rho(t)\} \right),
\label{eq:spin_boson_me}
\end{align}%
where $\sigma^+=\frac{1}{2}\left( \sigma_x + i \sigma_y \right)$/$\sigma^-=\frac{1}{2}\left( \sigma_x - i \sigma_y \right)$ are the raising/lowering operators. The computational basis state $|0\rangle$ is the excited state, with energy $\omega/2$, and $|1\rangle$ is the ground state, with energy $-\omega/2$, so that $\sigma^+=|0\rangle\langle 1|$. The Hamiltonian of the system is given by 

\begin{equation}
H(\omega) = \frac{\omega}{2}\sigma_z,    
\label{eq:hamiltonian}
\end{equation}
and the transition rates are 
\begin{equation}
\gamma_\downarrow = \Gamma(n_{\text{th}} + 1), \quad \gamma_\uparrow = \Gamma n_{\text{th}},
\label{eq:rates_bose_einstein}
\end{equation}
where $n_{\text{th}} = (e^{ \omega / k_B T} - 1)^{-1}$ is the expected number of excitations in the bath that are resonant with the system while $\Gamma$ represents the interaction strength between the system and the bath. For a diagonal initial state the excited-state population obeys $p_e(t)=p_e^{\mathrm{th}}+[p_e(0)-p_e^{\mathrm{th}}]\,e^{-\Gamma_T t}$, with $p_e^{\mathrm{th}}=n_{\mathrm{th}}/(2n_{\mathrm{th}}+1)=(1+e^{\omega/k_BT})^{-1}$ and relaxation rate $\Gamma_T=\gamma_\uparrow+\gamma_\downarrow=\Gamma(2n_{\mathrm{th}}+1)=\Gamma\coth(\omega/2k_BT)$, while coherences decay at rate $\Gamma_T/2$. In particular, an initial Gibbs state remains diagonal at all times. The thermal asymmetry in this system has been analysed in Ref.~\cite{Tejero2025}.

We consider two families of protocols, in all of which the system starts in a Gibbs state $\rho(T_{\mathrm{ini}})$ and is suddenly coupled to a bath at $T_{\mathrm{bath}}$. In the \emph{two-temperature protocol} a system at $T_C$ is heated by a bath at $T_H>T_C$, and a system at $T_H$ is cooled by a bath at $T_C$. In the \emph{three-temperature protocol} a warm temperature $T_W$ is fixed fixed, and $T_C$, and $T_H$ are determined by requiring that $\rho(T_C)$ and $\rho(T_H)$ are equally distant from $\rho(T_W)$, $F(\rho(T_C),\rho(T_W))=F(\rho(T_H),\rho(T_W))$, where $F(\rho,\sigma)=\mathrm{Tr}\sqrt{\sqrt{\sigma}\rho\sqrt{\sigma}}$ is the quantum fidelity \footnote{For the diagonal qubit states considered here it reduces to $F(\rho,\sigma)=\sqrt{pq}+\sqrt{(1-p)(1-q)}$, being $p$ and $q$ the excited-state populations of $\rho$ and $\sigma$, respectively.}. We then study the two quenches $T_C\to T_W$ (heating) and $T_H\to T_W$ (cooling), both under the same bath, and the reverse quenches $T_W\to T_H$ (heating) and $T_W\to T_C$ (cooling). Note that there are many different ways of defining quantum distances, and equidistance defined by fidelity is not equidistance in relative entropy, which is the measure used in Refs.~\cite{Lapolla2020,Ibanez2024}.

%As the temperature increases
%\begin{enumerate}
%    \item The total relaxation rate $\Gamma_{\text{rel}} = \gamma_\downarrow + \gamma_\uparrow = \Gamma(2n_{\text{th}} + 1)$ grows larger, spreading the Liouvillian eigenvalues further along the negative real axis.
 %   \item A higher bath temperature generates a larger spectral gap and populates a broader spectrum of fast-decaying Liouvillian modes.
%\end{enumerate}

In a two-temperature quench, heating and cooling evolve under different Liouvillians: the relaxation rate $\Gamma_T$ grows with the bath temperature, so the bath at $T_H$ relaxes the populations faster than the bath at $T_C$, and this alone favours the heating trajectory. In the three-temperature quench towards $T_W$ both initial states relax under the same Liouvillian, with the same rate $\Gamma_{T_W}$: the population deviation from equilibrium decays as $\delta p(0)\,e^{-\Gamma_{T_W}t}$ in both cases, and any asymmetry in a given distance measure comes from how that measure depends on the deviation, that is, from the geometry of the Gibbs family beyond linear response. The reverse quenches, $T_W\to T_C$ and $T_W\to T_H$, combine the two effects. The direction of the asymmetry is therefore a property of the measure and of the protocol: Refs.~\cite{Lapolla2020,Ibanez2024,Tejero2025} find faster heating for equidistant quenches, whereas Ref.~\cite{Manikandan2021} shows that few-level systems can display faster heating, faster cooling or no asymmetry depending on the rates and the distance measure. 

\subsection{The Quantum Otto Engine}
\label{sec:otto}

We also implement a single-qubit quantum Otto cycle [14,15] and analyse the effect of the thermal asymmetry on its performance. For this part we set the zero of energy at the ground state, $H(\omega)=\omega\,|e\rangle\langle e|$ with $|0\rangle=|e\rangle$, so that $E=\mathrm{Tr}(\rho H)=\omega\,p_e$. This shift does not change heats or the net work. The frequency is switched between $\omega_1$ and $\omega_2>\omega_1$ and the qubit is in contact with a hot bath ($T_H$) and a cold bath ($T_C$). The cycle has four strokes, each of which starts from the state at the end of the previous one:
\begin{enumerate}
\item[(1)] \emph{Heating}: at frequency $\omega_2$ the qubit thermalises with the hot bath
(duration $t_1$).
\item[(2)] \emph{Expansion}: the frequency is switched $\omega_2\to\omega_1$ and the qubit
relaxes with the hot bath at $\omega_1$ (duration $t_2$).
\item[(3)] \emph{Cooling}: at $\omega_1$ the qubit thermalises with the cold bath ($t_3$).
\item[(4)] \emph{Compression}: the frequency is switched $\omega_1\to\omega_2$ and the qubit
relaxes with the cold bath at $\omega_2$ ($t_4$).
\end{enumerate}
The frequency switches are instantaneous and preserve the populations, and the thermal
channels keep a diagonal state diagonal. The dynamics therefore reduces to the excited-state
population. In stroke $k$, with bath frequency $\omega_k$ and temperature $T_k$,
\begin{equation}
p_k = p^{\rm th}_k + \left(p_{k-1}-p^{\rm th}_k\right)e^{-\Gamma_{T_k}(\omega_k)\,t_k},
\qquad p^{\rm th}_k=\frac{1}{1+e^{\omega_k/T_k}},
\label{eq:strokes}
\end{equation}
where $\Gamma_T(\omega)=\Gamma\coth(\omega/2T)$ and $p_4$ closes the cycle with $p_0$ in the
limit cycle. Following Alicki \cite{Alicki1979}, the work is the energy change at fixed state when the
frequency is changed, and the heat is the energy exchanged during thermalisation:
\begin{align}
Q_1&=\omega_2(p_1-p_0), & W_2&=(\omega_1-\omega_2)\,p_1, & Q_2&=\omega_1(p_2-p_1),\\
Q_3&=\omega_1(p_3-p_2), & W_4&=(\omega_2-\omega_1)\,p_3, & Q_4&=\omega_2(p_4-p_3).
\end{align}
The net work extracted per cycle is
\begin{equation}
W_{\rm out}=-(W_2+W_4)=(\omega_2-\omega_1)(p_1-p_3),
\end{equation}
which is positive if and only if $p_1>p_3$. For complete thermalisation of strokes 1 and 3
this is equivalent to $\omega_1/\omega_2>T_C/T_H$; at the Carnot point
$\omega_1/\omega_2=T_C/T_H$ the ideal work vanishes. The power is $P=W_{\rm out}/\tau_{cycle}$, with
$\tau_{cycle}=\sum_k t_k$, and the efficiency is $\eta=W_{\rm out}/Q_{\rm hot}$, with
$Q_{\rm hot}=Q_1+Q_2$ (the heat taken from the hot bath). If strokes 2 and 4 are instantaneous
($t_2=t_4=0$) one recovers the textbook value $\eta=1-\omega_1/\omega_2$. In general the
strokes exchange heat during the frequency changes, so $\eta$ depends on the durations.
The instantaneous energy is $E(t)=\omega(t)\,p_e(t)$.

\section{Methods}

\subsection{Purification of Mixed Initial States}

Non-equilibrium thermalization and thermal asymmetry protocols frequently start from mixed states, such as a thermal Gibbs state $\rho(T_{\mathrm{init}}) = e^{-\beta_{\mathrm{init}} H}/\mathrm{Tr}(e^{-\beta_{\mathrm{init}} H})$. Because gate-based quantum circuits require pure initial states, we need to transform the initial mixed state in a pure one. To do so we use a method called {\it purification} \cite{NielsenChuang2010,Watrous2018}. This method adds an auxiliary purifying system $a_{\mathrm{pur}}$.

As density matrices are positive, the initial density matrix can be diagonalised in a form  $\rho(0) = \sum_i p_i |v_i\rangle\langle v_i|$, with $p_i \ge 0$ and $\sum_i p_i = 1$. By extending the system Hilbert space with $a_{\mathrm{pur}}$, we construct the entangled pure bipartite state

\begin{equation}
|\Psi(0)\rangle = \sum_{i} \sqrt{p_i} \, |i\rangle_{a_{\mathrm{pur}}} \otimes |v_i\rangle_{q_{\mathrm{sys}}},
\label{eq:purification_state}
\end{equation}
where the vectors $|i\rangle_{a_{\mathrm{pur}}}$ represent an arbitrary basis of the system's Hilbert space. It is clear now that tracing over the purification auxiliary system reproduces the initial mixed state exactly: $\mathrm{Tr}_{a_{\mathrm{pur}}}\left[ |\Psi(0)\rangle\langle\Psi(0)| \right] = \rho(0)$. The purifying system only needs a dimension at least equal to the rank of $\rho(0)$, so for a single qubit one auxiliary qubit suffices. 

For a single-qubit system, the quantum register therefore consists of three distinct qubits
\begin{enumerate}
    \item $q_0 \equiv q_{\mathrm{anc}}$: the Sz.-Nagy dilation ancilla qubit.
    \item $q_1 \equiv q_{\mathrm{sys}}$: the physical system qubit of interest.
    \item $q_2 \equiv q_{\mathrm{pur}}$: the state purification ancilla qubit.
\end{enumerate}

\subsection{Tomography}

Once the evolution of the system has been calculated, we need to reconstruct the state. Quantum state tomography provides the statistical framework necessary to experimentally reconstruct the full density matrix $\rho$ of an arbitrary quantum system from empirical measurement data ~\cite{Smithey1993,James2001,BlumeKohout2010}. Because a single projective measurement irreversibly collapses the quantum state and yields only partial information, tomography requires measuring an ensemble of identically prepared system copies across an informationally complete set of non-commuting observables. For the single-qubit thermalization models simulated in this work, this is achieved by applying local basis rotations prior to computational readout to extract the expectation values of the Pauli operators, $\langle \sigma_x \rangle$, $\langle \sigma_y \rangle$, and $\langle \sigma_z \rangle$. The experimental density matrix is subsequently reconstructed via the Bloch-vector decomposition,
\begin{equation}
\rho_{\mathrm{exp}} = \frac{1}{2}\left[ \id + \langle\sigma_x\rangle\sigma_x + \langle\sigma_y\rangle\sigma_y + \langle\sigma_z\rangle\sigma_z \right].
\label{eq:bloch_reconstruction}
\end{equation}
Within the Sz.-Nagy dilation architecture, these tomographic expectation values are computed exclusively from the system qubit, and not the auxiliary ones. To estimate the expectation values of the Pauli operators, the system qubit is subjected to a rotation gate prior to the computational measurement.

To estimate the expectation values, let us define $C_{s, a}^{(\alpha, B)}(t)$ as the experimental shot counts obtained for Kraus branch $\alpha$ and measurement basis $B$, where $s \in \{0, 1\}$ is the system qubit measurement outcome and $a \in \{0, 1\}$ is the dilation auxiliary measurement outcome. Projecting onto the successful dilation subspace requires selecting only the outcomes where $a = 0$. The branch-summed, unnormalized projected probabilities are computed as
\begin{equation}
P(s, B; t) = \sum_{\alpha=1}^{n_K} \frac{C_{s, 0}^{(\alpha, B)}(t)}{N_{\mathrm{shots}}^{(\alpha)}},
\label{eq:projected_branch_sum}
\end{equation}
where $N_{\mathrm{shots}}^{(\alpha)} = \sum_{s, a} C_{s, a}^{(\alpha, B)}(t)$ is the total shot allocation per circuit. The expectation values of the Pauli observables are then evaluated via
\begin{equation}
\langle \sigma_k(t) \rangle = \frac{P(0, k; t) - P(1, k; t)}{N_k(t)},  \quad k \in \{x, y, z\},
\label{eq:pauli_expectations}
\end{equation}
where $N_k(t)\equiv P(0,k;t)+P(1,k;t)$. From these expectation values, the experimental density matrix $\rho_{\mathrm{exp}}(t)$ is reconstructed through the Bloch-vector representation by the use of Eq. \eqref{eq:bloch_reconstruction}.  For ideal circuits, $\sum_\alpha K_\alpha^\dagger K_\alpha=\id$ implies $N_k=1$. On hardware, gate and readout errors make $N_k\neq 1$ (it measures the post-selection weight), so we divide by $N_k$ and report $N_k$ as a diagnostic. The shot-noise uncertainties follow from the multinomial counts of each circuit. With $4096$ shots they are of the order of $10^{-3}$ in the fidelity, far below the systematic deviations of the hardware from the exact curves (Sec.~\ref{sec:res_thermalisation}), so we do not show error bars in the figures. 

\subsection{Execution on IBM Quantum Processors}
\label{sec:ibm_quantum}

The full circuit sequence is the following: 

\begin{enumerate}
    \item Create the initial state  $|\Psi(0)\rangle$, defined in Eq. \eqref{eq:purification_state}.
    \item Apply the dilated gate $U_\alpha(t)$ given by Eq. \eqref{eq:sz_nagy_block}. 
    \item Apply local tomographic rotations to  the system qubit and measure in the computational basis.
\end{enumerate}

To benchmark the dilation pipeline under realistic physical constraints, the open-system dilation circuits were deployed to superconducting quantum processors from IBM\footnote{Backend \texttt{ibm\_aachen}, Heron R2 processor with 156 qubits used in sets of three. The two-temperature data were taken on 27 October, the three-temperature data on 17 December, and the Otto heat engine on December 22 (2026). 
Each Kraus branch, measurement basis, time point and quench is a separate circuit, so a quench with $N_t$ time points needs $3\,n_K N_t$ circuits ($n_K\le4$). The circuits were transpiled with Qiskit and run with $4096$ shots each. No error mitigation was applied. }.

\section{Results}
In this section we report the results of the thermalisation protocols, obtained from the exact solution and from IBM Quantum hardware, and of the Otto cycle.

\subsection{Thermalisation times}
\label{sec:res_thermalisation}

All  experiments use $\hbar=k_B=1$, $\Gamma=1$,, and $4096$ shots per circuit, and were run on \texttt{ibm\_aachen}. For the thermalisation ones we take also $\omega=1$ Times are given in function of the dimensionless expression $\Gamma \,t$. Each curve has $N_t=30$ time points. In the three-temperature protocol they are equally spaced up to $\Gamma t=4$ (spacing $0.138$), and the temperatures are $T_C=0.02$, $T_H=9.9$ and $T_W=0.5449$. These satisfy the equidistance condition of Sec.~\ref{sec:thermal_asymmetries}, $F(\rho(T_C),\rho(T_W))=F(\rho(T_H),\rho(T_W))=0.9286$. In the two-temperature protocol $T_C=0.2014$ and $T_H=1.5$, with $F(\rho(T_C),\rho(T_H))=0.8585$. The heating curve was recorded up to $\Gamma t=0.361$ (spacing $0.0124$) and the cooling curve up to $\Gamma t=2.110$ (spacing $0.0728$).

We define the thermalisation time $\tau_\epsilon$ as the first time at which $F\ge1-\epsilon$, and the asymmetry ratio as $R=\tau_\epsilon^{\mathrm{cool}}/\tau_\epsilon^{\mathrm{heat}}$. We take $\epsilon=0.03$, because the slowest hardware curve ($T_H\to T_C$ in the two-temperature protocol) never reaches $F=0.98$. For the hardware data, $\tau_\epsilon$ is the first measured time at which the median of the fidelity at that point and its two neighbours reaches $1-\epsilon$, which suppresses isolated outliers. Its resolution is therefore the time spacing of the curve. Where the hardware thermalisation time equals the first measured point after $t=0$, it is only an upper bound, and the corresponding $R$ a lower bound. The values are collected in Table~\ref{tab:times}. We quote no uncertainties on the hardware values. The shot noise is small (the standard error of the fidelity from the $4096$ shots is $1.4\times10^{-3}$ on average over all points, and $4.3\times10^{-3}$ at most), while the deviations of the hardware from the exact curves are systematic and not statistical. 

\paragraph{Relaxation towards the common bath $T_W$.}
\begin{figure}[t]
\centering
\includegraphics[width=0.6\textwidth]{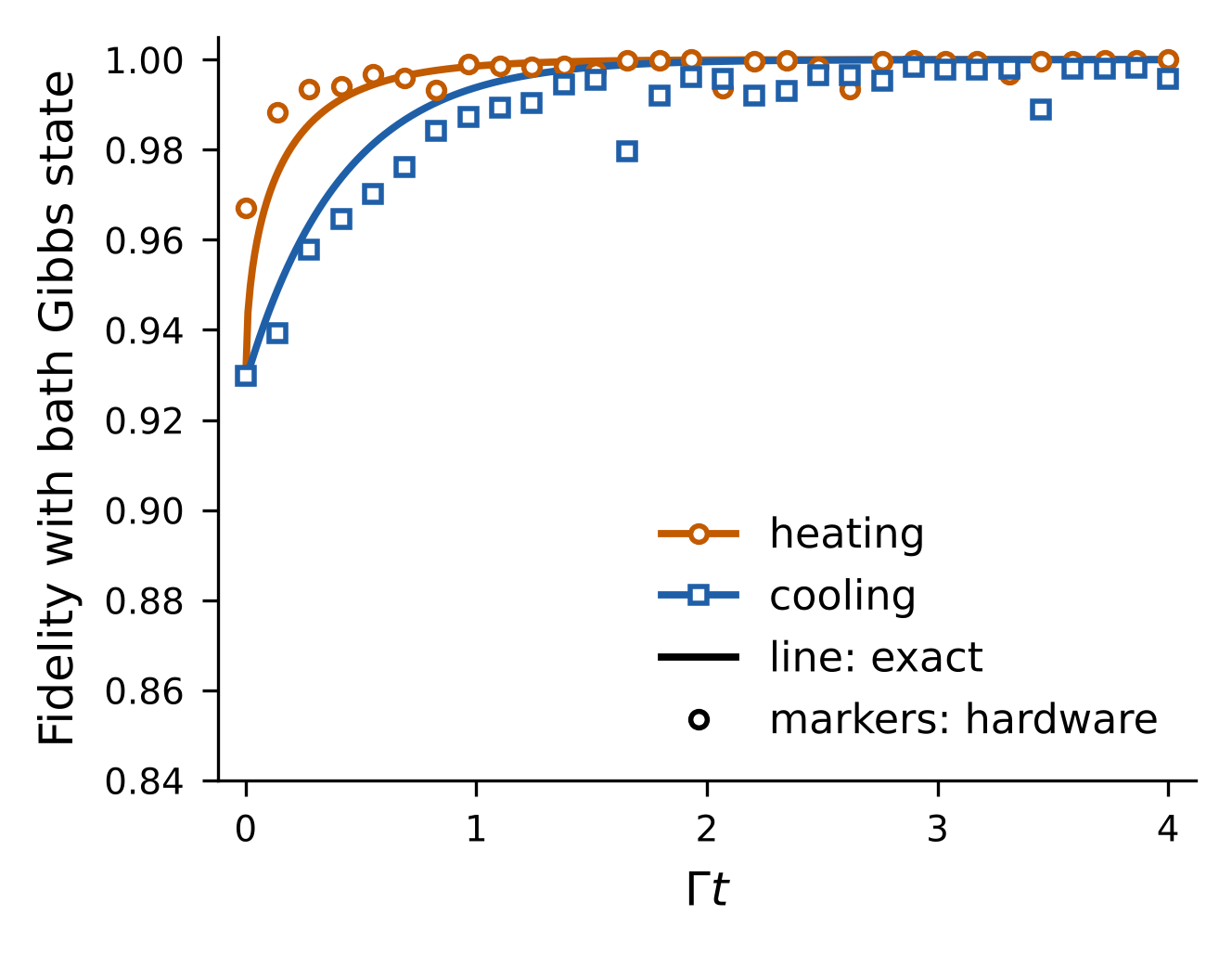}
\caption{Fidelity with the bath state $\rho(T_W)$ for heating ($T_C\to T_W$, orange circles) and cooling ($T_H\to T_W$, blue squares). Lines: exact solution. Open markers: IBM hardware (\texttt{ibm\_aachen}, $4096$ shots per circuit, $\Gamma=0.1$). Both initial states have $F=0.9286$ with $\rho(T_W)$. No error bars are shown, since the shot noise is far below the systematic deviations.}
\label{fig:towards}
\end{figure}
Both quenches in Fig.~\ref{fig:towards} are generated by the same Liouvillian, with rate $\Gamma_{T_W}=1.38\,\Gamma$, so any difference between the two curves cannot come from the relaxation spectrum. The exact solution nevertheless shows heating that is faster than cooling: $\tau_{0.03}=0.102$ for $T_C\to T_W$ against $0.359$ for $T_H\to T_W$, so $R=3.54$. The hardware reproduces the ordering. Heating reaches $F\ge0.97$ already at the first measured point after the start ($\Gamma t=0.138$), and cooling at $\Gamma t=0.552$, so $R\ge4.0$.

\paragraph{Relaxation away from $T_W$.}
\begin{figure}[t]
\centering
\includegraphics[width=0.6\textwidth]{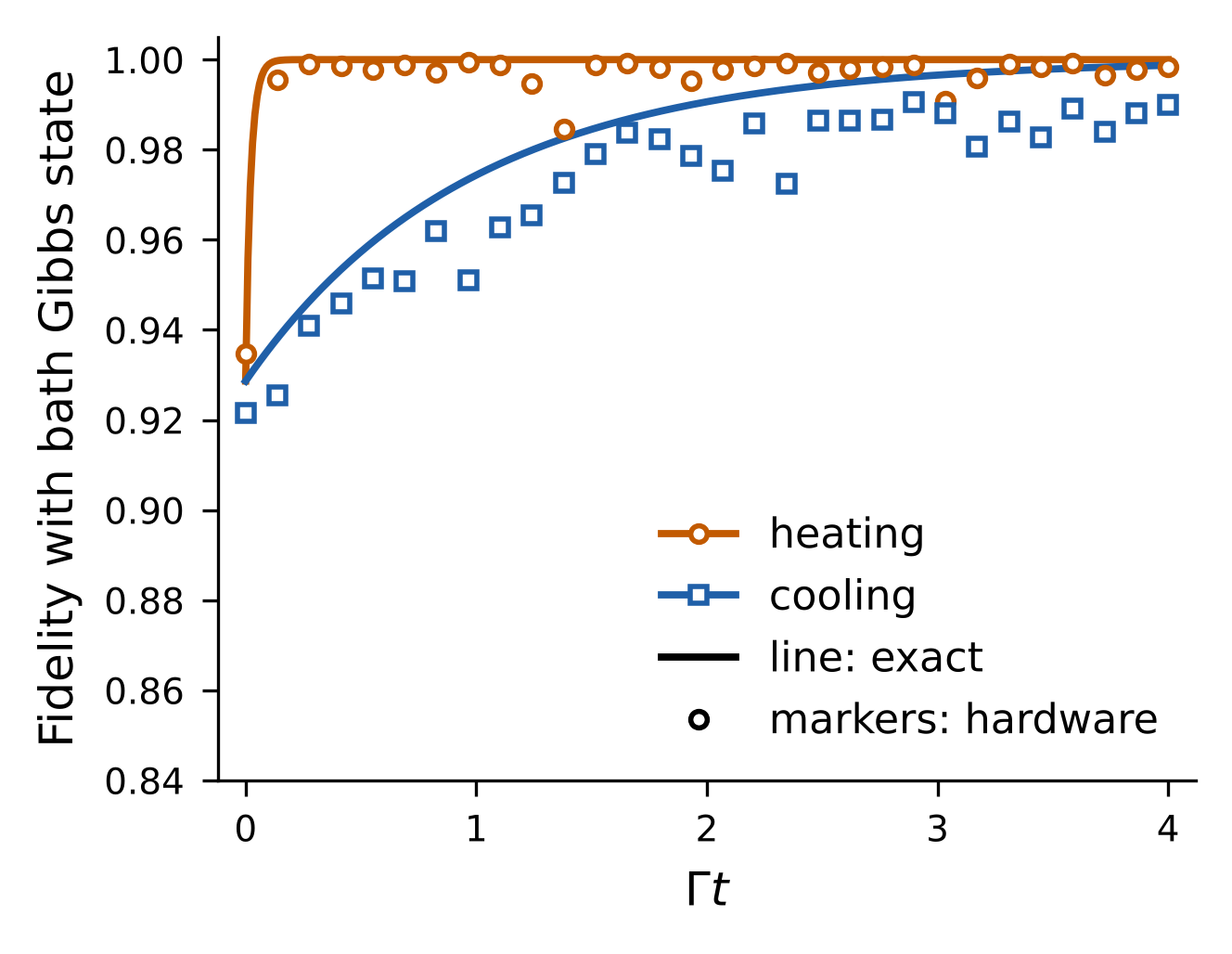}
\caption{Fidelity with the bath state for the reverse quenches $T_W\to T_H$ (heating, orange circles) and $T_W\to T_C$ (cooling, blue squares). Lines: exact solution. Open markers: IBM hardware (\texttt{ibm\_aachen}, $4096$ shots per circuit, $\Gamma=0.1$).}
\label{fig:from}
\end{figure}
In Fig.~\ref{fig:from} the two Liouvillians differ, with $\Gamma_{T_H}=19.8\,\Gamma$ and $\Gamma_{T_C}=1.00\,\Gamma$, so the asymmetry combines a rate effect and a geometric effect. The exact solution gives $\tau_{0.03}=0.0187$ for heating and $0.845$ for cooling, so $R=45.1$. The time spacing of the hardware data ($0.138$) is larger than the exact heating time, so the heating curve is not resolved: the first point after the start already has $F=0.996$. The cooling curve reaches $F\ge0.97$ at $\Gamma t=1.38$, so $R\ge10.0$.

\paragraph{Two-temperature protocol.}
\begin{figure}[t]
\centering
\includegraphics[width=0.6\textwidth]{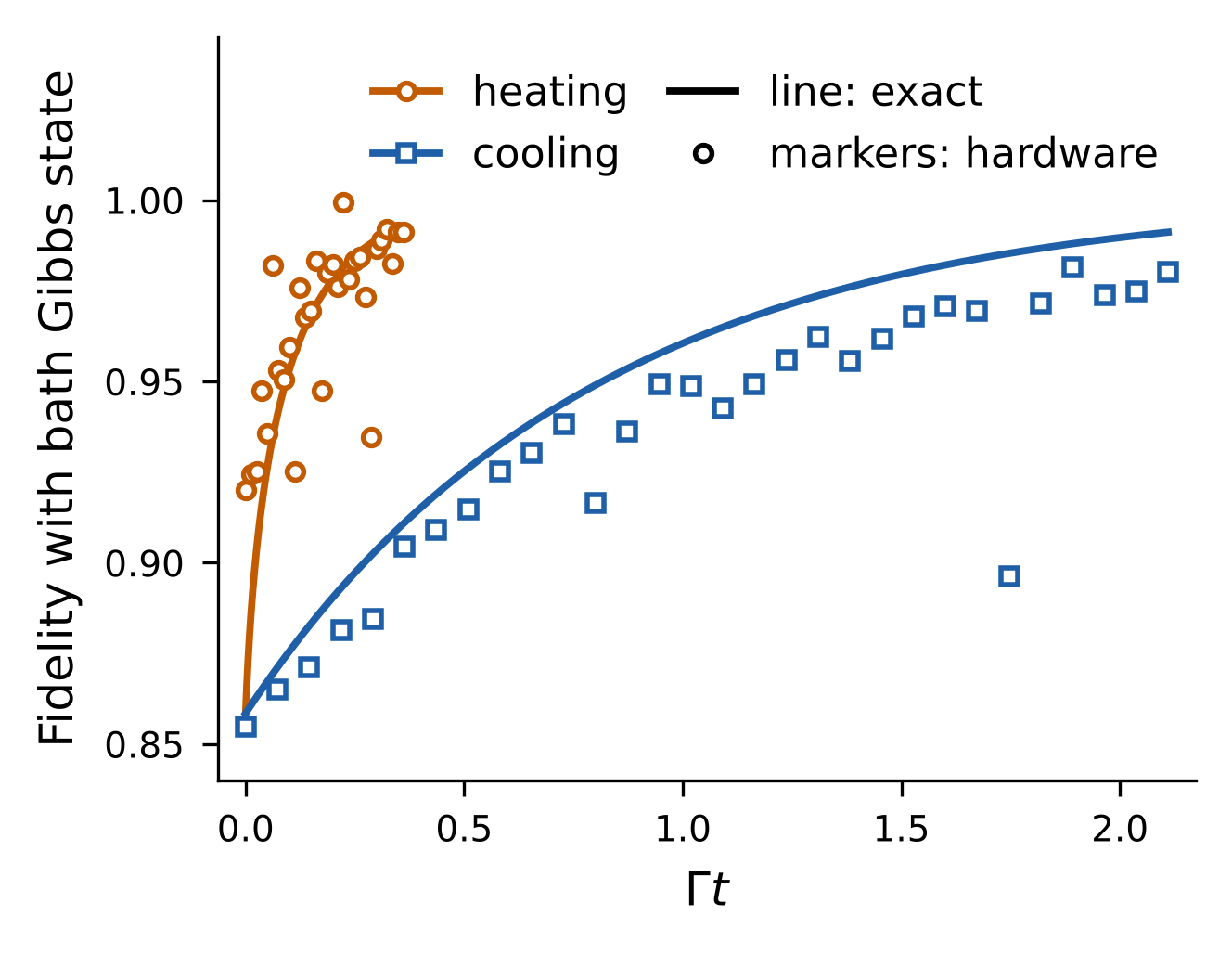}
\caption{Fidelity with the bath state in the two-temperature protocol, for heating ($T_C\to T_H$, orange circles) and cooling ($T_H\to T_C$, blue squares). Lines: exact solution. Open markers: IBM hardware (\texttt{ibm\_aachen}, $4096$ shots per circuit). The two curves cover different time ranges (see text).}
\label{fig:twoT}
\end{figure}
In the two-temperature protocol (Fig.~\ref{fig:twoT}) the relaxation rates are $\Gamma_{T_H}=3.11\,\Gamma$ and $\Gamma_{T_C}=1.01\,\Gamma$. The exact times are $\tau_{0.03}=0.156$ for heating and $1.21$ for cooling, so $R=7.74$. The hardware gives $0.174$ and $1.82$, so $R=10.4$. The hardware data scatter around the exact curves with an rms deviation of $0.022$ in the fidelity for both heating and cooling. The largest single deviation, $0.089$, is the cooling point at $\Gamma t=1.75$.

\begin{table}[t]
\caption{Thermalisation times $\tau_{\epsilon}$ ($\epsilon=0.03$, i.e.\ $F\ge0.97$, in units of $1/\Gamma$) and asymmetry ratios $R=\tau^{\mathrm{cool}}_{\epsilon}/\tau^{\mathrm{heat}}_{\epsilon}$. Hardware values have a resolution equal to the time spacing of each curve. Values with an inequality are limited by this resolution (see text).}
\label{tab:times}
\centering
\begin{tabular}{lcc}
\hline
Quench & Exact & Hardware\\
\hline
$T_C\to T_W$ (heating) & $0.102$ & $\le0.138$\\
$T_H\to T_W$ (cooling) & $0.359$ & $0.552$\\
$R$ (3 temperatures, towards $T_W$) & $3.52$ & $\ge4.0$\\
$T_W\to T_H$ (heating) & $0.0187$ & $\le0.138$\\
$T_W\to T_C$ (cooling) & $0.845$ & $1.38$\\
$R$ (3 temperatures, away from $T_W$) & $45.1$ & $\ge10.0$\\
$T_C\to T_H$ (heating, 2T) & $0.156$ & $0.174$\\
$T_H\to T_C$ (cooling, 2T) & $1.21$ & $1.82$\\
$R$ (two temperatures) & $7.76$ & $10.4$\\
\hline
\end{tabular}
\end{table}

\paragraph{Hardware deviations.}
In all three protocols the hardware reproduces the exact ordering, with heating faster than cooling, but it differs from the exact solution in two systematic ways. First, the initial hardware state of the coldest preparations has too much excited-state population. For $T_C\to T_W$ the measured $\rho_{00}(0)$ is $0.0154$ where the exact value is below $10^{-20}$, and for $T_C\to T_H$ it is $0.0474$ against $0.0069$. The initial fidelity with the bath state is therefore higher than the exact one, by $0.038$ and $0.062$ respectively. For the other four curves it differs from the exact value by less than $0.008$. This makes the hardware heating curves from the cold state start closer to the target, and can inflate $R$ (for example $10.4$ against $7.74$ in the two-temperature protocol).
Second, the cooling curves relax more slowly than the exact ones and plateau below the exact fidelity. The mean of the last five points is $0.9958$ for $T_H\to T_W$, $0.9867$ for $T_W\to T_C$ and $0.9764$ for $T_H\to T_C$, against exact values $1.0000$, $0.9983$ and $0.9891$, and the measured excited-state population keeps an excess ($0.198$ against $0.140$, $0.026$ against $0.003$ and $0.088$ against $0.052$, respectively). The hardware cooling times are $1.5$, $1.6$ and $1.5$ times the exact ones, while the heating times agree with the exact ones within the time resolution ($1.1$ for the two-temperature heating curve, where the spacing is smallest).

\subsection{Otto heat engine}
\label{sec:res_otto}

\begin{figure}[t]
  \centering
  \includegraphics[width=\linewidth]{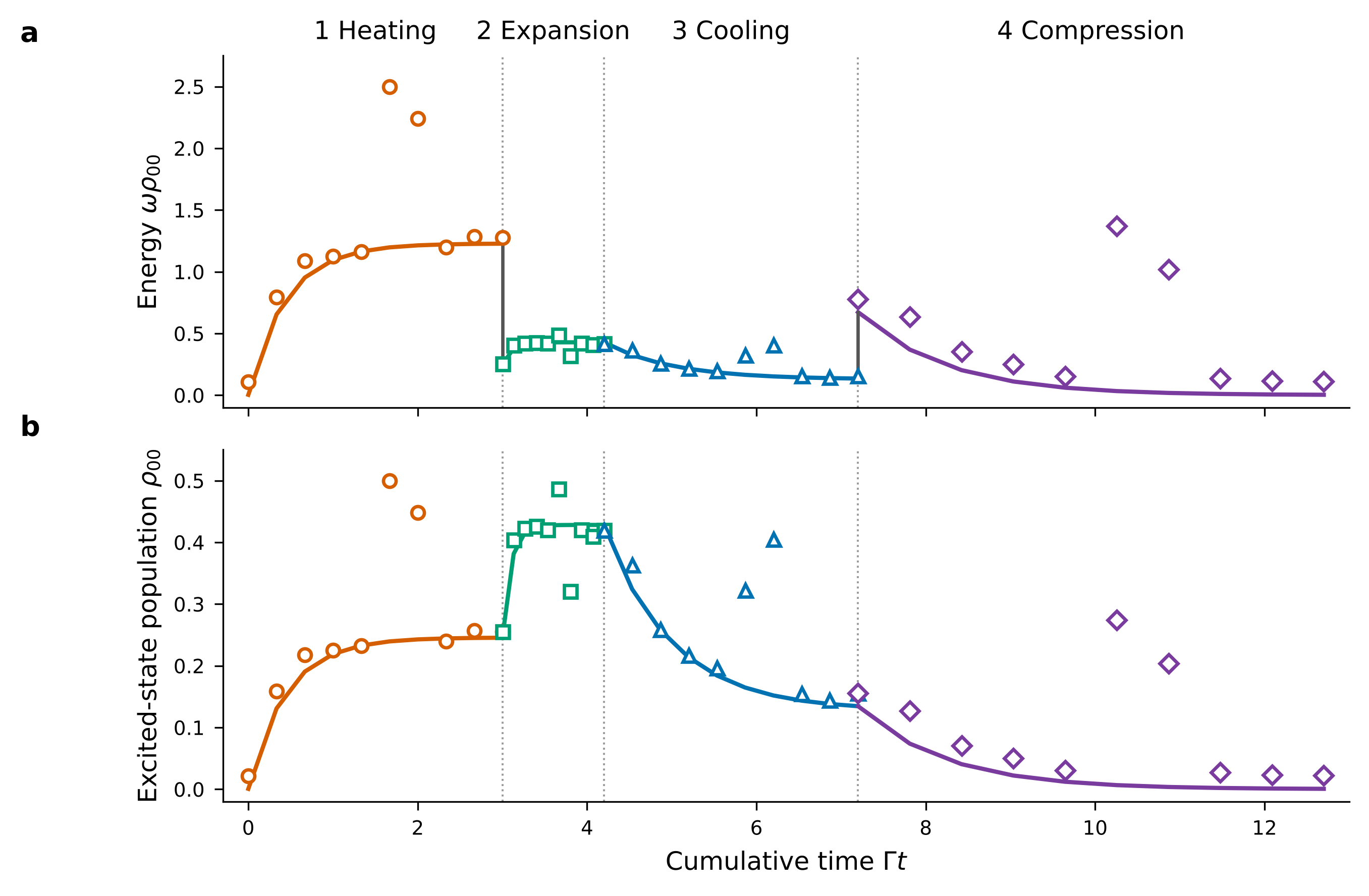}
  \caption{Quantum Otto cycle on \texttt{ibm\_aachen} (4096 shots per point).
  (a) Energy $\omega \rho_{00}$ and (b) excited-state population $\rho_{00}$ as a
  function of the cumulative time $\Gamma t$, with $\Gamma=0.1$, $\omega_1=1$, $\omega_2=5$,
  $T_C=0.5$ and $T_H=5$. The strokes are: 1, heating ($\omega_2$, $T_C\to T_H$);
  2, expansion ($\omega_2\to\omega_1$, bath at $T_H$); 3, cooling ($\omega_1$, $T_H\to T_C$);
  4, compression ($\omega_1\to\omega_2$, bath at $T_C$). Each stroke has 10 time steps and
  starts from the state at the end of the previous one. The data correspond to the last of
  10 consecutive cycles. The vertical lines in the energy plot mark the frequency switches; their height is the work. Lines: theory. Open markers: hardware.}
  \label{fig:otto}
\end{figure}

We now consider the quantum Otto cycle of Sec.~\ref{sec:otto}, with $\omega_1=1$,
$\omega_2=5$, $T_C=0.5$ and $T_H=5$, so that $\omega_1/\omega_2=0.2>T_C/T_H=0.1$.
The cycle was run for 10 consecutive cycles with 10 time steps per stroke and 4096 shots;
the initial point of each cycle is the last of the previous one, and Fig.~\ref{fig:otto}
shows the last cycle. The strokes thermalise for $\Gamma t=3$, $1.2$, $3$ and $5.5$, so a
cycle lasts $\Gamma t=12.7$, i.e.\ $\tau_{cycle}=127$.

The relaxation rate depends on the bath temperature: $\Gamma_T/\Gamma=2.16$ and $10.0$ in the
hot-bath strokes~1 and~2, against $1.31$ and $1.00$ in the cold-bath strokes~3 and~4.
Strokes~2 and~4, which differ most, were given durations $1.2$ and $5.5$; strokes~1 and~3 have the
same duration. Overall, the hot-bath strokes last $\Gamma t=4.2$ in total and the cold-bath
strokes $8.5$, about twice as long, so the cold side limits the cycle time. The heat
exchanged per unit time in each stroke (the heat divided by the stroke duration) shows the same
asymmetry: in the hardware data it is $+0.039$ and $+0.014$ in strokes~1 and~2, and $-0.009$ and
$-0.012$ in strokes~3 and~4.

Table~\ref{tab:otto} gives the heat and work of each stroke, computed from the end-of-stroke
populations. The cycle operates as a heat engine. The hardware delivers a net work
$W_{\rm out}=0.399$ per cycle, about $90\%$ of the theoretical value $0.444$, which corresponds
to a power $P=3.1\times10^{-3}$ (theory $3.5\times10^{-3}$) and an efficiency $\eta=0.30$
(theory $0.32$). This lies well below $1-\omega_1/\omega_2=0.8$ and the Carnot value $0.9$,
because the strokes are of finite duration and strokes~2 and~4 also exchange heat with the
baths. The hardware energy balance closes within $0.006$, against exact closure in the theory.
A few points of each stroke (the 6th and 7th) deviate strongly from the theory; they do not
enter the heat and work, which depend on the end-of-stroke values only.

\begin{table}[t]
\centering
\caption{Heat and work per stroke (units $\hbar=\omega_1=1$) and cycle power for the
cycle of Fig.~\ref{fig:otto}. $W_{\rm out}=-(W_2+W_4)$, $P=W_{\rm out}/\tau_{cycle}$,
$\tau_{cycle}=127$, $\eta=W_{\rm out}/Q_{\rm hot}$.}
\label{tab:otto}
\begin{tabular}{lrr}
\hline
 & Theory & Hardware \\
\hline
$Q_1$ (heating)     & $+1.224$ & $+1.170$ \\
$W_2$ (expansion)   & $-0.982$ & $-1.023$ \\
$Q_2$               & $+0.183$ & $+0.164$ \\
$Q_3$ (cooling)     & $-0.294$ & $-0.264$ \\
$W_4$ (compression) & $+0.538$ & $+0.623$ \\
$Q_4$               & $-0.669$ & $-0.666$ \\
\hline
$Q_{\rm hot}=Q_1+Q_2$  & $1.407$ & $1.334$ \\
$Q_{\rm cold}=Q_3+Q_4$ & $-0.963$ & $-0.929$ \\
$W_{\rm out}$          & $0.444$ & $0.399$ \\
$P$                    & $3.5\times10^{-3}$ & $3.1\times10^{-3}$ \\
$\eta$                 & $0.32$ & $0.30$ \\
\hline
\end{tabular}
\end{table}

\section{Conclusions}

We have implemented digital quantum simulations of qubit thermalisation on IBM quantum
processors and used them to study the asymmetry between heating and cooling processes.
The simulated dynamics follow the exact thermalisation law, with rate
$\Gamma_T=\Gamma\coth(\omega/2T)$, which depends on the bath temperature and the qubit
frequency. As a consequence, relaxation towards a hot bath is faster than towards a cold one.
The hardware results for the two- and three-temperature protocols reproduce this asymmetry
in the evolution of the populations and of the fidelity with the Gibbs state of the bath.
Because the hardware is affected by systematic errors beyond shot noise, we compare the
experiments with the exact curves and do not attach statistical error bars to the markers.

We then applied the same scheme to a quantum Otto cycle in which every stroke thermalises
with its own bath. For $\omega_1=1$, $\omega_2=5$, $T_C=0.5$ and $T_H=5$, the cycle on
\texttt{ibm\_aachen} delivers a net work $W_{\rm out}=0.399$ per cycle, a power
$P=3.1\times10^{-3}$ and an efficiency $\eta=0.30$, about $90\%$ of the theoretical work
($0.444$, $P=3.5\times10^{-3}$, $\eta=0.32$). The thermal asymmetry has a direct operational
consequence: the strokes in contact with the hot bath last $\Gamma t=4.2$ in total, while those in
contact with the cold bath last $8.5$, so the cold side limits the cycle time. We also derived
that the net work is positive if and only if $p_1>p_3$, which for complete thermalisation requires
$\omega_1/\omega_2>T_C/T_H$.

Our results show that current quantum processors reproduce the qualitative features of thermal
processes, including the heating--cooling asymmetry and the operation of a heat engine, but
with systematic deviations: the hardware cooling times are about $1.5$ times the exact ones,
and the Otto work is about $90\%$ of the theoretical value. These deviations, together with
isolated outlying points, are the main limitation. Future work includes error mitigation,
optimising the stroke durations to maximise the power, and extending the simulations to larger
systems and to non-Markovian baths.

\section{Acknowledgements}
We acknowledge funding from the Ministry of Science and Innovation, the Ministry of Universities, the Ministry for Digital Transformation and of Civil Service, and AEI (10.13039/501100011033) of the Spanish Government through project PID2024-162155OB-I00. We are also grateful for the computing resources and related technical support provided by PROTEUS, the supercomputing center of Institute Carlos I for Theoretical and Computational Physics in Granada, Spain. This work has been carried out in collaboration with the ADA (Agencia Digital de Andalucía), making use of infrastructure provided by ANIA (Centro de Inteligencia Artificial de Andalucía).

\section*{Use of AI tools}
During the preparation of this work the authors used the generative AI assistant Claude (Anthropic) model Sonnet 5.5, to help with the analysis of the experimental data (computing thermalisation times and producing the figures from the data files), to improve the language and structure of the text, to draft the description of the Results, and to look up and cross-check bibliographic references. The experiments, the choice of protocols and parameters, and the physical interpretation are the work of the authors. The authors reviewed, verified and edited all AI-assisted material, checked the numerical results and the references, and take full responsibility for the content of the paper. No AI tool is listed as an author.

\section*{Data availability}

The data generated in this work, together with the codes used to generate them, will be released upon publication. Additional data are available from the corresponding author upon reasonable request. 

\section*{Bibliography}
\bibliography{Biblio_revised}% Produces the bibliography via BibTeX.

\end{document}